\documentclass[11pt,a4paper]{article}
\usepackage[T1]{fontenc}
\usepackage{lmodern}
\usepackage{amsmath,amssymb,amsthm}
\usepackage[margin=2.6cm]{geometry}
\usepackage{booktabs}
\usepackage{hyperref}
\usepackage{microtype}
\newtheorem{theorem}{Theorem}
\newtheorem{lemma}[theorem]{Lemma}
\newtheorem{corollary}[theorem]{Corollary}
\theoremstyle{remark}
\newtheorem{remark}[theorem]{Remark}
\newcommand{\Z}{\mathbb Z}

\newcommand{\C}{\mathbb C}
\newcommand{\arsinh}{\operatorname{arsinh}}
\newcommand{\TV}{\mathrm{TV}}
\title{Absence of Phase Transitions in the Repulsive\\
Blume--Emery--Griffiths Model\\ on the Square and Honeycomb Lattices}
\author{Paulo C. Lima\\
\small Departamento de Matem\'atica, ICEx, Universidade Federal de Minas Gerais, Brazil}
\date{December 2026}
\begin{document}
\maketitle
\begin{abstract}
We consider the spin-one Blume--Emery--Griffiths model on the square
lattice with nearest-neighbor pair energy
$-[\sigma_i\sigma_j+y\sigma_i^2\sigma_j^2+
x(\sigma_i^2+\sigma_j^2)]$.
Throughout the region $x\leq0$, $y\leq-1$ we prove that, at every
positive temperature, the Gibbs measure is unique, it satisfies
exponential strong spatial mixing with constants uniform over the
region, and the pressure is jointly real analytic in the inverse
temperature and both interaction parameters. Uniqueness also holds
for the limiting zero-temperature specification. The region contains
the whole antiquadrupolar--disordered (AD) line, where previous
results gave absence of magnetization under additional restrictions,
while uniqueness and analyticity were available only at sufficiently
high temperature; we obtain both at every positive temperature. It contains the ferromagnetic--antiquadrupolar--disordered
(FAD) triple point, where uniqueness was known at zero and at positive
temperature; the same argument recovers it and adds analyticity of
the pressure at every positive temperature. In the disordered region
$D$ it covers the whole sector $x<0$, $y\leq-1$, substantially
extending earlier uniqueness and analyticity criteria. Consequently,
in two dimensions there are none of the phase transitions predicted
by the mean-field theory of Hoston and Berker at FAD
(ferromagnetic--disordered) and on AD
(antiquadrupolar--disordered), and none of the reentrant ordering it
predicts in $D$.
The same results hold on the honeycomb lattice.
The proof adapts the correlation-decay method based on the
connective constant of self-avoiding walks, developed for the
hard-core model, to this three-state system. It combines an exact
multicomponent ratio recursion, a quadratic contraction estimate in
nonlinear potential coordinates and an extension of the recursion to
complex parameters. A finite algebraic positivity certificate
supplies the key quantitative inequality.
\end{abstract}

\section{Introduction}

The Blume--Emery--Griffiths (BEG) model \cite{BEG71} exhibits a rich phase
diagram even with nearest-neighbor interactions. In particular,
the mean-field study of repulsive biquadratic coupling by Hoston
and Berker \cite{HB91} predicts phase transitions at FAD and on AD,
from an ordered phase at low temperature to the disordered phase,
and reentrant ordering in the disordered ground-state region $D$
near these points. Two different
forms of order are relevant here: ferromagnetic order, characterized
by spontaneous magnetization, and antiquadrupolar order, characterized
by unequal occupations of the two sublattices of the bipartite
lattice. Either form of order may occur at intermediate temperatures
in the mean-field phase diagram. Renormalization-group investigations
\cite{NB93} suggest that the possibility of reentrance depends
strongly on the dimension.

The disordered ground-state region is
$D=\{(x,y):x<0,\ 1+2x+y<0\}$, and the antiquadrupolar--disordered
interface is AD $=\{(0,y):y<-1\}$, with endpoint FAD $(0,-1)$.
Previous results include correlation estimates in the AD interface
and in parts of $D$ \cite{L16,L20a}, convergent free-energy expansions
in a portion of $D$ \cite{LJP20}, and all-temperature Gibbs uniqueness
in a portion of $D$ via Dobrushin's criterion \cite{L21}.
On AD, Lima \cite{L20a} obtained an all-temperature result
in every dimension $d\geq2$: there exists a threshold $y_d<-1$
such that for $y<y_d$ the limiting magnetization vanishes
at every positive temperature.
For instance, the sufficient condition in two dimensions is
\[
64e^{-\beta|y|}\sinh\beta<1.
\]
Writing $a=|y|>1$, the maximum of its left-hand side over
$\beta>0$ is attained at $\beta=\operatorname{arctanh}(1/a)$
and equals $64e^{-a\operatorname{arctanh}(1/a)}/\sqrt{a^2-1}$.
Consequently, the condition holds uniformly in temperature
for $a$ greater than the threshold determined by setting
this maximum equal to one (approximately $23.5514$).

In \cite[Theorem~5]{LMPS23}, a different method based on
percolation gives vanishing magnetization on AD in two
dimensions under the condition
\[
e^{-\beta|y|}\cosh\beta<\frac{1-p_c}{2p_c},
\]
where $p_c$ is the site-percolation threshold of the usual
four-neighbor square lattice; the matching graph used in
the proof has threshold $1-p_c$.
This condition improves the expansion criterion at sufficiently
low temperatures and is satisfied, for every fixed $y<-1$,
when $\beta$ is sufficiently large. Unlike the expansion
criterion, however, the percolation condition alone cannot
hold at all positive temperatures for any fixed $y$:
as $\beta\downarrow0$ its left-hand side tends to one,
whereas its right-hand side is approximately $0.344$.
These two results concern the vanishing of magnetization, not
Gibbs uniqueness on AD. Even where the former holds at every
positive temperature, the usual inference to uniqueness via FKG
is unavailable on this line, as explained below.

At the FAD point in dimension two, Lima, Mariani, Procacci and
Scoppola \cite{LMPS23} proved uniqueness at zero temperature.
As they noted, this fact also follows from Higuchi's earlier work
on the lattice Widom--Rowlinson model \cite{H83}.
More recently, Borel, Procacci, Sanchis and Scoppola
\cite{BPSS26} established uniqueness at every positive
temperature at FAD, using a random-cluster representation
and a coupling with subcritical Bernoulli site percolation.

The relation between magnetization and uniqueness depends
crucially on the interaction parameters. The results of Lebowitz
and Monroe \cite{LM72} give the FKG lattice condition for the BEG
model in the natural order $-1<0<1$ precisely when $|y|\leq1$
at positive temperature. To see the sharpness of this range
in our normalization, let $W(s,t)=e^{\beta(st+ys^2t^2)}$.
For $s<s'$ and $t<t'$ in the spin space, one has
\[
\log\frac{W(s,t)W(s',t')}{W(s,t')W(s',t)}
=\beta(s'-s)(t'-t)\big[1+y(s+s')(t+t')\big].
\]
The possible values of $(s+s')(t+t')$ are $-1,0,1$.
Thus all these inequalities hold if and only if $|y|\leq1$;
the one-site terms involving $x$ cancel from the ratio.
All finite-volume Gibbs weights then satisfy the lattice
condition. Conversely, a violating pair inequality also
violates the finite-volume lattice condition by fixing the spins
at every other site.

Within this strip, vanishing spontaneous magnetization implies
Gibbs uniqueness (see also \cite{CGLM73}). Indeed, the
maximal and minimal Gibbs measures, $\mu^+$ and $\mu^-$, admit a
monotone coupling. By spin reversal their single-site
magnetizations are opposite, so if the maximal magnetization
vanishes the expected nonnegative difference of coupled spins at
each site is zero. The coupled configurations thus agree almost
surely, yielding $\mu^+=\mu^-$ and uniqueness. This argument
was used to establish uniqueness in part of $D$ in \cite{L20a};
the restriction to the FKG strip motivated the subsequent
Dobrushin analysis in \cite{L21}.

On AD, however, $y<-1$ and the usual FKG lattice condition
fails: $W(0,0)W(+1,+1)<W(0,+1)W(+1,0)$. Hence the foregoing
argument from absence of magnetization does not apply.
The difficulty is not merely a limitation of the estimates in
\cite{L20a,LMPS23}: magnetization is not an order parameter for
antiquadrupolar ordering. Indeed, two distinct Gibbs measures
$\mu_{\mathcal E}$ and $\mu_{\mathcal O}$, exchanged by a translation
interchanging the even and odd sublattices $\mathcal E$ and
$\mathcal O$, could both be invariant under
spin reversal and hence have zero magnetization at every site.
They could nevertheless satisfy, for $i\in\mathcal E$ and
$j\in\mathcal O$,
\[
\mu_{\mathcal E}(\sigma_i^2)>\mu_{\mathcal E}(\sigma_j^2),
\qquad
\mu_{\mathcal O}(\sigma_i^2)<\mu_{\mathcal O}(\sigma_j^2).
\]
Thus even vanishing of all spin-flip-odd correlations cannot by
itself exclude antiquadrupolar ordering. Nor do the earlier
magnetization estimates establish analyticity of the pressure.
Our theorem applies outside the FKG strip and also includes its
boundary $y=-1$.

There is also a genuine obstruction to applying the single-site
Dobrushin criterion near AD, as noted in \cite{L21}. For example,
at $x=0$, $y<-1$, compare the conditional law at a site when all
its neighbors are zero with that when just one neighbor is $+1$.
The former is uniform on $\{-1,0,1\}$, while the latter converges
to the point mass at zero as $\beta\to\infty$. The total variation
distance tends to $2/3$, which exceeds $1/4$, the upper bound
required for each of the four equal lattice influence coefficients.
At any fixed sufficiently large finite $\beta$ the obstruction
persists for $x<0$ sufficiently close to zero, by continuity.
Thus in this sector it is not merely a particular upper estimate
of the Dobrushin coefficients that is insufficient.

Here we establish a single result for the entire square-lattice
quadrant $x\leq0$, $y\leq-1$ (Theorem~\ref{thm:main}): at every
positive temperature the Gibbs measure is unique, it satisfies
exponential strong spatial mixing, and the pressure is jointly real
analytic. Three cases deserve to be singled out.
\begin{enumerate}
\item On the AD line we obtain uniqueness, exponential strong spatial
mixing and analyticity of the pressure at every positive temperature,
and uniqueness also at zero temperature, with no restriction on the
temperature or on the strength of the biquadratic repulsion. Except
at sufficiently high temperature, where general criteria such as
Dobrushin's apply, both uniqueness and analyticity are new on this
line. At zero temperature the limiting specification is the
hard-core gas with activity $2$, for which uniqueness was known
\cite{RSTVY13}.
\item At the FAD point we recover the uniqueness at every positive
temperature of \cite{BPSS26}, and at zero temperature of
\cite{LMPS23,H83}, and we add analyticity of the pressure at every
positive temperature.
\item In the disordered region $D$ we cover the whole sector $x<0$,
$y\leq-1$, up to the AD line and the FAD point.
\end{enumerate}
The same results hold on the honeycomb lattice (Section~\ref{sec:honeycomb}).

On the AD line our result is a qualitative strengthening of the
earlier results on absence of magnetization, not simply an extension
of the range of parameters in which magnetization vanishes:
uniqueness excludes antiquadrupolar ordering as well as magnetic
ordering, and the complex-parameter argument establishes
analyticity, which does not follow from uniqueness alone.

In the interior of $D$, the theorem covers the whole sector
$x<0$, $y\leq-1$. In particular, it reaches arbitrarily close to AD
and FAD, a direction singled out in the conclusions of \cite{LJP20}
as requiring new methods beyond their polymer expansion.
It thus substantially extends the earlier criteria for uniqueness
and analyticity in this sector \cite{LJP20,L21}.
The analyticity holds in a full neighborhood of each point at
positive temperature, including points on AD and at FAD.
The result also gives a rigorous contrast with the mean-field phase
diagrams of \cite{HB91}, whose parameters are related to ours by
$y=K/J$ and $x=-\Delta/(zJ)$. At FAD itself \cite[Fig.~1(f)]{HB91},
the mean-field theory predicts ferromagnetic order at low positive
temperatures and a transition to the disordered phase as the
temperature increases; the ferromagnetic phase also reenters $D$ at
intermediate temperatures, in a strip with $x<0$ whose phase
boundary reaches zero temperature at FAD. On the AD line, for
$y=-1.5$, $-3$ and $-3.5$ \cite[Fig.~1(g)--(i)]{HB91}, it predicts in
the same way antiquadrupolar order at low positive temperatures, a
transition to the disordered phase, and antiquadrupolar reentrance
into $D$ along AD. Hoston and Berker indicate that these mean-field
results apply in three dimensions. In two dimensions
Theorem~\ref{thm:main} excludes all of them: at FAD, on AD and in the
sector $x<0$, $y\leq-1$ of $D$, the Gibbs measure is unique and the
pressure is analytic at every positive temperature, on the square
and on the honeycomb lattice. The ferromagnetic reentrance into $D$
near the line $DF$ for $y=-0.5$ \cite[Fig.~1(e)]{HB91} lies outside
this sector.

Finally, the same recursive estimates apply uniformly down to
zero temperature. In particular, they recover the uniqueness at
the FAD point which was established at zero and positive temperatures
in separate works \cite{LMPS23,BPSS26}, and they add the analyticity
of the pressure there. The FAD point is therefore not an exceptional
case requiring a separate argument.

The uniqueness and analyticity conclusions are logically distinct.
In particular, uniqueness of an infinite-volume Gibbs measure at
real parameters does not by itself provide analyticity of the
pressure. The point of our approach is that one quantitative
estimate serves both purposes: in real potential coordinates it
controls the propagation of boundary disagreements, whereas in a
complex neighborhood it controls the accumulation of perturbations
of the interaction weights and prevents partition-function zeros.

One way to understand the improvement over the single-site
Dobrushin criterion is to distinguish two aspects of the
propagation of a perturbation. One is the sensitivity of a local
recursive map to its inputs; the other is the number of possible
paths along which the perturbation can propagate. The Dobrushin
criterion bounds a sum of worst-case single-site influences.
Here, instead, we bound a sum of \emph{squared} derivatives of
an exact recursion, in coordinates adapted to the model, and
combine it with a bound on the number of self-avoiding walks.
The resulting criterion depends on the geometry of the lattice
and on the simultaneous values of the child ratios, rather than
on four independently maximized single-site influences.

Our method belongs to the correlation-decay approach developed in
theoretical computer science for the hard-core model and related
systems. Weitz \cite{W06} reduced strong spatial mixing for two-spin
systems to a tree of self-avoiding walks. For multi-spin systems,
Gamarnik and Katz \cite{GK12} introduced a computation tree obtained
by deleting one vertex at a time; the telescoping recursion of
Section~\ref{sec:recursion} is of this type, written for ratios and
with incidence assignments. Sinclair, Srivastava, \v{S}tefankovi\v{c}
and Yin \cite{SSSY17} combined a potential function with the
connective constant of the graph and obtained strong spatial mixing
for the hard-core model on graphs of connective constant $\mu$
whenever the activity is below $\lambda_c(\mu)=\mu^\mu/
(\mu-1)^{\mu+1}$; for $\Z^2$ see also
\cite{RSTVY13,VVY15}. That absence of zeros in a complex neighborhood
follows from such contraction estimates was shown by Peters and
Regts \cite{PR19} and by Liu, Sinclair and Srivastava \cite{LSS22}.
What is new relative to these works is the treatment of the
three-state BEG recursion: the recursion carries
the two signs of the spin, the contraction is measured in a block norm
over them, and a single estimate (Lemma~\ref{lem:contraction}) holds
uniformly over the whole parameter quadrant, including the hard
constraints at zero temperature. We use the published upper bound
$2.679192495$ for the connective constant of $\Z^2$ \cite{PT00};
the argument requires an upper bound below $2.6852$
(Remark~\ref{rem:margin}). No
expansion in small or large inverse temperature is required.

The paper is organized as follows. Section~\ref{sec:model} introduces
the model, states the main theorem and reformulates the interaction
in terms of three Boltzmann weights. Section~\ref{sec:recursion}
derives an exact recursion for ratios of restricted partition
functions. A quadratic contraction estimate for this recursion is
established in Section~\ref{sec:contraction}, with the rational
certificate for one of its inequalities given in
Appendix~\ref{app:cert}. In Section~\ref{sec:mixing}, the local
contraction is combined with the growth rate of self-avoiding walks
to prove exponential spatial mixing and uniqueness, including the
zero-temperature corollary. Section~\ref{sec:analytic}
extends the recursive argument to complex parameters, yielding a
zero-free neighborhood and analyticity of the pressure.
Section~\ref{sec:honeycomb} extends the results to the honeycomb
lattice and, for uniqueness and spatial mixing, to more general
graphs. Section~\ref{sec:comments} concludes with comments on the
zero-temperature limits and the role of dimension.

\section{Model and main result}\label{sec:model}

We first specify the model and state the uniqueness and analyticity
theorem. A convenient rewriting of the Boltzmann weights will then
provide the starting point for the recursive analysis.

Let $\sigma_i\in\{-1,0,1\}$ for $i\in\Z^2$. For a finite set
$\Lambda$ and a fixed exterior configuration, the Hamiltonian is
the sum of the pair energy
\[
-\big[\sigma_i\sigma_j+y\sigma_i^2\sigma_j^2+
x(\sigma_i^2+\sigma_j^2)\big]
\]
over nearest-neighbor edges with at least one endpoint in $\Lambda$.
The reduced pressure is
\[
p(\beta,x,y)=\lim_{\Lambda\uparrow\Z^2}
|\Lambda|^{-1}\log Z_\Lambda(\beta,x,y)
\]
along square boxes, with any fixed boundary convention; the
finite-range boundary correction vanishes in the limit.

\begin{theorem}\label{thm:main}
At every real point $(\beta,x,y)$ with $\beta>0$, $x\leq0$,
$y\leq-1$, the BEG model on $\Z^2$ has a unique infinite-volume
Gibbs measure. More precisely, there exist constants $C<\infty$ and
$\rho\in(0,1)$, uniform over the stated real parameter region,
such that, for any finite volume and any two boundary conditions
$\tau,\widetilde\tau$ differing on a nonempty set $\mathcal S$,
the single-site marginals at $i$ satisfy
\[
\|\pi_i^\tau-\pi_i^{\widetilde\tau}\|_{\TV}
\leq C\rho^{\operatorname{dist}(i,\mathcal S)}.
\]
Here $\pi_i^\tau$ is the law of $\sigma_i$ under the
finite-volume Gibbs distribution with boundary condition $\tau$,
$\|\mu-\nu\|_{\TV}=\max_E|\mu(E)-\nu(E)|$, and the distance is the
nearest-neighbor lattice distance. The bound also holds in the
presence of common additional spin fixings (for an unfixed site $i$).
The pressure $p$ is jointly real analytic in a neighborhood of
each such point, including the boundary points $x=0$ and $y=-1$.
\end{theorem}

\begin{corollary}\label{cor:zero}
For every $(x,y)$ with $x\leq0$ and $y\leq-1$, the
zero-temperature Gibbs specification, defined by the
$\beta\to\infty$ limits of the finite-volume conditional laws,
has a unique Gibbs measure and satisfies the same uniform
boundary-influence estimate as Theorem~\ref{thm:main} for its
finite-volume conditional laws. In particular, this holds on
the entire AD line and at FAD.
\end{corollary}

Here the zero-temperature assertion concerns the limiting
conditional specification, not the number of ground-state
configurations. No analyticity at zero temperature is asserted.
We prove Corollary~\ref{cor:zero} at the end of
Section~\ref{sec:mixing}.

The proof uses independent coordinates
\[
q=e^{4\beta x},\qquad A=e^{\beta(y+1)},\qquad B=e^{\beta(y-1)}.
\]
Then $0<q\leq1$ and $0<B\leq A\leq1$.
Each site of $\Lambda$ belongs to four edges of the Hamiltonian,
so the factor
$e^{\beta x\sigma_i^2}$ from each such edge gives the single-site
weight $q^{\sigma_i^2}$. After discarding factors depending only
on exterior spins, the normalized edge matrix, in the order
$0,+1,-1$, is
\[
W=\begin{pmatrix}1&1&1\\1&A&B\\1&B&A\end{pmatrix}.
\]
The single-site weights in the same order are $1,q,q$.
Thus the normalized partition function is a polynomial in the
three weights $q,A,B$. The discarded factors change the real
reduced pressure only by a vanishing boundary term. In what
follows we work with this normalized model; the independence of
$q,A,B$ will be useful in Section~\ref{sec:analytic}.

\section{Exact ratio recursion}\label{sec:recursion}

To control the dependence of the Gibbs specification on its
boundary condition, we express the single-site marginals in terms
of ratios of restricted partition functions. The telescoping
identity below is exact on the square lattice, without replacing
the lattice by a tree. It also identifies the geometry of the
recursive dependencies used in the next two sections.

We allow a finite induced subgraph $G$ of $\Z^2$ with independently
assigned exterior spins at every missing incidence. An incidence is a
pair $(i,e)$ with $i\in G$ and $e$ an edge of $\Z^2$ joining $i$ to a
vertex outside $G$; given an assignment $\tau$ of spins to the
incidences,
\[
Z_G(\tau)=\sum_{\sigma\in\{-1,0,1\}^G}\ \prod_{i\in G}q^{\sigma_i^2}
\prod_{\{i,j\}\subset G}W(\sigma_i,\sigma_j)
\prod_{(i,e)}W(\sigma_i,\tau_{(i,e)}),
\]
the second product running over the edges of $G$. In particular,
the exterior spins associated with two incidences of the same removed
vertex need not agree. Since $W(\cdot,0)\equiv1$, a free incidence is
the same as an incidence assigned spin zero. It is important to
allow incidence assignments rather than only ordinary boundary
configurations: during telescoping, some edges leading to a
deleted site are assigned its old spin and others are assigned
its new spin. Allowing these intermediate systems makes the
recursion exact.

For $i\in G$ and $v\in\{-1,1\}$ write
\[
R_i(v)=\frac{Z_G(\sigma_i=v)}{Z_G(\sigma_i=0)}.
\]
These ratios determine the single-site probabilities:
\[
\pi_i(0)=\frac{1}{1+R_i(+1)+R_i(-1)},\qquad
\pi_i(v)=R_i(v)\pi_i(0).
\]
At positive real weights, fixing the spins away from $i$
shows that the weight for $v$ divided by the weight for zero
lies between $qB^4$ and $q$. Averaging over the system with
$i$ fixed to zero gives the same bounds on $R_i(v)$.

Order the $k$ neighbors $j_1,\ldots,j_k$ of $i$ in $G$.
For a fixed $v$, let $G_l$ denote $G-i$ with the newly missing
incidences at $j_1,\ldots,j_l$ assigned $v$ and the others assigned
$0$. The partition function ratio telescopes:
\[
R_i(v)=w_i(v)\prod_{l=1}^k\frac{Z_{G_l}}{Z_{G_{l-1}}},
\]
where $w_i(v)$ is $q$ times the product of the weights
$W(v,\tau_{(i,e)})$ over the incidences $(i,e)$ of $i$. Indeed, the numerator and denominator,
after fixing and deleting $i$, differ by precisely these factors
and by the change of weights at the $k$ neighbors. The intermediate
ratio $Z_{G_l}/Z_{G_{l-1}}$ is the expectation of
$W(v,\sigma_{j_l})$ in $G_{l-1}$: all other factors cancel.
For instance, if $k=2$, the first factor is the expectation
of $W(v,\sigma_{j_1})$ with both new incidences set to zero;
the second is the expectation of $W(v,\sigma_{j_2})$ with
the new incidence at $j_1$ already set to $v$. This change of
measure between the two expectations is essential. In general,
one cannot replace the expectation of a product of the edge
weights by the product of their expectations in the same
system, since the neighbors may be correlated through paths in
$G-i$. The telescoping identity accounts for exactly these
correlations, while making one deletion at each recursion step.
In the system $G_{l-1}$, set
$r_l=2R_{j_l}(+1)$, $s_l=2R_{j_l}(-1)$.
With $U=2R_i(v)$, the resulting identity is
\begin{equation}\label{eq:recursive}
U=2w_i(v)\prod_{l=1}^k f_l,\qquad
f_l=\frac{1+h_l}{1+t_l},\quad
t_l=\frac{r_l+s_l}{2},\quad
h_l=\frac{a r_l+b s_l}{2},
\end{equation}
where $(a,b)=(A,B)$ for $v=+1$ and $(B,A)$ for $v=-1$.
The child systems may depend on $v$, a point used explicitly below.
At real weights, $0<w_i(v)\leq1$, $0\leq r_l,s_l\leq2$ and
$1/3\leq f_l\leq1$.
Along any recursion branch, the graph is reduced by the removal of
a vertex at each step. Thus the root has at most four children, and
all subsequent vertices have at most three children. The geometric
branches are self-avoiding walks.

\section{A quadratic contraction}\label{sec:contraction}

We now study the sensitivity of the recursion in
Section~\ref{sec:recursion} to its child ratios. A nonlinear change
of variables makes it possible to bound the sum of squared
influence coefficients by a constant strictly smaller than the
reciprocal of an upper bound on the square-lattice connective
constant. Two choices of the change of variables handle complementary
ranges of the interaction weights.

\subsection*{Motivation for the choice of coordinates}

The hard-core limit on AD gives a useful starting point for
the choice of potential. Indeed, at $A=B=0$ the two occupied
spin signs have the same weight and the same admissibility
condition. Thus their two ratios agree in every child system:
$r_j=s_j=u_j$, and $f_j=(1+u_j)^{-1}$. Equation
\eqref{eq:recursive} reduces to the scalar hard-core recursion
\[
U=2w_i(v)\prod_j(1+u_j)^{-1}.
\]
The effective activity is $2q$ before accounting for fixed
incidences, since either sign can be used at an occupied site.
For positive inputs and output, the derivative of this scalar
recursion in the coordinates $\phi_1(u)=\arsinh\sqrt u$ is
\[
\left|\frac{\partial\phi_1(U)}
 {\partial\phi_1(u_j)}\right|
=\sqrt{\frac{U}{1+U}\frac{u_j}{1+u_j}}.
\]
In particular, large child ratios, which individually increase
the second factor, simultaneously decrease the output ratio
$U$. This reflects the repulsive interaction and provides a
way of exploiting a trade-off that is lost if all influence
coefficients are maximized independently. The calculation is
understood by continuity when a hard constraint forces a ratio
to vanish.

For the general BEG interaction, the two signs need not have
equal ratios. In particular, near FAD it matters whether an
occupied neighbor has the same or the opposite sign as the
root. We retain both ratios and bound their combined influence
on each output sign. The following one-parameter family of
potentials includes the hard-core choice but allows the
relative weight of large ratios in the derivative estimate
to be adjusted.

For $c>0$ let $\phi_c(u)=\arsinh\sqrt{cu}$.
The inverse is $u=c^{-1}\sinh^2\phi_c(u)$.
For a fixed output sign (a \emph{row} of the recursion), regard the
transformed output
$\phi_c(U)$ as a scalar function of the $k$ two-component inputs
$(\phi_c(r_j),\phi_c(s_j))$. Let $L_j$ be the sum of the absolute
values of the two partial derivatives in the $j$th child block.
We use this block norm because the error at a child will be
measured by the maximum over its two signs.

For example, for the positive output sign,
\[
\frac{\partial U}{\partial r_j}
=\frac{U(A-f_j)}{2(1+h_j)},\qquad
\phi_c'(u)=\frac{\sqrt c}{2\sqrt{u(1+cu)}}.
\]
Combining these identities by the chain rule, and doing the same
for $s_j$, yields
\begin{equation}\label{eq:J}
L_j^2=\frac{U}{1+cU}J_c(r_j,s_j;A,B),\qquad
J_c=\frac{\big[\sqrt{r(1+cr)}|A-f|
 +\sqrt{s(1+cs)}|B-f|\big]^2}{4(1+h)^2}.
\end{equation}
For the negative row we interchange $r$ and $s$.
This formula extends continuously to zero ratios.

\subsection*{The local estimate}

To anticipate the role of the particular constant in the lemma,
suppose a product of derivatives along each path has squared
mass whose sum at depth $n$ is at most a constant times $s_*^n$.
If there are at most a constant times $\lambda^n$ paths, the
Cauchy--Schwarz inequality bounds their total absolute mass
by a constant times $(\lambda s_*)^{n/2}$. Thus the relevant
target is $s_*<1/\lambda$, not a bound of one on the sum of
absolute derivatives at every step. The choice $\lambda=2.68$
is just above the published upper bound for the square-lattice
connective constant. Section~\ref{sec:mixing} makes this
argument precise.

\begin{lemma}\label{lem:contraction}
Put $\lambda=67/25$, and let $c=1$ if $A\le1/2$ and $c=1/4$ if
$A>1/2$. For all real parameters $0<q\leq1$, $0<B\leq A\leq1$,
either row, every $k\leq3$, every prefactor $0<w_i(v)\leq1$ and all
child ratios $r_j,s_j\in[0,2]$, the map \eqref{eq:recursive} satisfies
$\lambda\sum_{j=1}^k L_j^2<1$.
The inequality has a uniform strict margin in the respective closed
domains of weights and inputs. In particular there is a constant
$s_*<1/\lambda$ bounding $\sum_jL_j^2$, simultaneously in both
regimes (with the corresponding choice of $c$).
\end{lemma}
\begin{proof}
We split the proof into two overlapping ranges of $A$. For
strong suppression of neighboring equal spins, the hard-core
potential yields a convenient bound in terms of $1-f$. In the
complementary range, we use another member of the family and
a logarithmic bound in terms of $1/f$.

\medskip
\noindent\textit{Case 1: $A\leq1/2$.}
Take $c=1$. Write $t=(r+s)/2$ and let
$\bar b=(Ar+Bs)/(r+s)\in[B,A]$ be the weighted mean of the row
weights, so that $h=\bar bt$; put $V=(A-\bar b)(\bar b-B)$. Weighted Cauchy--Schwarz in \eqref{eq:J} gives
\[
J_1\leq\frac{t/(1+t)}{(1+\bar bt)^2}
\big[(1-\bar b)^2+V(1+t)^2\big].
\]
Indeed, the Cauchy--Schwarz bound on the squared numerator of
\eqref{eq:J} that keeps the dependence on $t$ is
\[
\begin{split}
&\big[\sqrt{r(1+r)}|A-f|+
\sqrt{s(1+s)}|B-f|\big]^2\\
&\qquad\leq (2+r+s)\big[r(A-f)^2+s(B-f)^2\big].
\end{split}
\]
The last inequality uses the factors $\sqrt{1+r},\sqrt{1+s}$
and $\sqrt r|A-f|,\sqrt s|B-f|$, respectively.
The weighted mean of $A-f,B-f$ with weights
$r/(r+s),s/(r+s)$ is $-(1-\bar b)/(1+t)$ and their variance
is $V$. Substitution, using $h=\bar bt$, gives the asserted bound.
Since $B\leq \bar b\leq A\leq1/2$, we have
$V\leq A\bar b(1-\bar b)$, using $A-\bar b\leq A(1-\bar b)$.
Also, for $0\leq t\leq2$,
\[
\frac{1+2t+\bar bt^2}{(1+t)^2}
\geq 1-\left(\frac{t}{1+t}\right)^2\geq\frac59>A.
\]
Hence $V\leq \bar b(1-\bar b)(1+2t+\bar bt^2)/(1+t)^2$.
Substituting this bound into the preceding estimate gives
an upper bound with numerator proportional to
$(1-\bar b)[(1-\bar b)+\bar b(1+2t+\bar bt^2)]=(1-\bar b)(1+\bar bt)^2$.
Consequently $J_1\leq (1-\bar b)t/(1+t)=1-f$ (the case $t=0$
follows by continuity). Put $z_j=1/f_j$ and
$z=(\prod_j z_j)^{1/3}$, padding the row with $z_j=1$ if needed.
Using $U\leq2/z^3$ and the arithmetic--geometric mean inequality
for $1/z_j$ gives
\[
\sum_j L_j^2\leq \frac{6(z-1)}{z(z^3+2)}<\frac{149}{400}.
\]
The last inequality is equivalent to
$149z^4-2102z+2400>0$.
Its minimum on $z\geq0$ is at $z_*=(2102/596)^{1/3}$;
$(3200/2102)^3>2102/596$ implies positivity at that point.
Now $\lambda\cdot149/400=9983/10000<1$.

\medskip
\noindent\textit{Case 2: $1/2\leq A\leq1$.}
Take $c=1/4$.
The quantity $\log(1/f_j)$ is natural here because the
recursion is multiplicative: its sum over the children is
$\log(2w_i(v)/U)$ for positive output. A bound on $J_c$ affine in this logarithm
therefore converts the sum of the local squared influences
into a function of a single quantity $\prod_j1/f_j$, just
as the geometric mean did in the first case.
We establish the estimate
\begin{equation}\label{eq:tangent}
2\lambda J_c<\frac52\log(1/f)+\frac{23}{100}.
\end{equation}
For fixed $r,s$, introduce $z=1/f$. The expression
\[
J_c=\frac{\big[\sqrt{r(1+cr)}|Az-1|+
\sqrt{s(1+cs)}|Bz-1|\big]^2}{4(1+t)^2}
\]
is convex in the coordinates $(Az,Bz,z)$, as is
$2\lambda J_c-(5/2)\log z$. If $(A,B)$ is a convex combination
of the four vertices
$(1/2,0),(1/2,1/2),(1,0),(1,1)$ with coefficients $\theta_i$,
then $f=\sum_i\theta_i f_i$ and the new coordinates are a
convex combination of the corresponding vertex coordinates
with coefficients $\theta_i f_i/f$. Thus it suffices to check
\eqref{eq:tangent} at those four vertices for $r,s\in[0,2]$.
Convexity is used in the transformed coordinates, not in
$(A,B)$, and the reduction to the four vertices holds for every
pair of child ratios.

For $z\geq1$, the derivative of
$\log z-2(z-1)/(z+1)$ is $(z-1)^2/[z(z+1)^2]\geq0$,
and the difference vanishes at $z=1$. Applying this with
$z=1/f$ yields the rational lower bound on the logarithm
used below.

Using $\log(1/f)\geq2(1-f)/(1+f)$, it suffices at each vertex
to establish
\begin{align}
&\frac{\lambda}{2}\Big[
\sqrt{r(1+cr)}\big|A-1+(A-B)s/2\big|\notag\\
&\hspace{28mm}+\sqrt{s(1+cs)}\big|B-1+(B-A)r/2\big|
\Big]^2\notag\\
&\qquad <
\left[\frac{23}{100}+\frac{5(t-h)}{2+t+h}\right]
(1+h)^2(1+t)^2.\label{eq:rational}
\end{align}
The algebraic certificate in Appendix~\ref{app:cert} verifies this
strict inequality at each vertex by positivity of polynomial
coefficients in the Bernstein basis, without subdividing the square.

Finally put $\zeta=\prod_j 1/f_j$. By summing \eqref{eq:tangent},
padding with zero $J_c$ and $f=1$ if necessary, we get
\[
2\lambda\sum_j J_c<\frac52\log\zeta+\frac{69}{100}<\frac12+\zeta.
\]
For the second inequality, the tangent of $e^u$ at
$u=\log(5/2)$ gives
\[
\zeta+\tfrac12-\tfrac52\log\zeta-\tfrac{69}{100}
\geq\tfrac{231}{100}-\tfrac52\log(5/2)>0.
\]
The last inequality follows from $\log(5/2)<231/250$,
as verified by the first five terms of the exponential series.
Since $U\leq2/\zeta$, we conclude
\[
\lambda\sum_j L_j^2
\leq\frac{2\lambda\sum_j J_c}{\zeta+1/2}<1.
\]
Strict inequalities on compact input domains yield uniform margins.
\end{proof}

\begin{remark}\label{rem:margin}
The margin in Case~1 is small at the hard-core point $A=B=0$,
which is the zero-temperature limit on AD. There the bound of
Case~1 is attained: for $w_i(v)=1$, three children and
$r_j=s_j=z-1$ one has exactly
$\sum_jL_j^2=6(z-1)/[z(z^3+2)]$. Its maximum, approximately
$0.37241$ at $z\approx1.5223$, gives
$\lambda\sum_jL_j^2\approx0.99806$, against the bound $9983/10000$
of the proof. Consequently the argument needs an upper bound below
$1/0.37241\approx2.6852$ for the connective constant of $\Z^2$,
which \cite{PT00} provides. With activity $a$ in place of $2$, the
same quadratic estimate closes for $\lambda=67/25$ only up to
$a\approx2.006$, whereas the analysis of \cite{SSSY17}, optimized
for the hard-core recursion, gives strong spatial mixing on graphs
of connective constant $\mu$ for all activities below
$\lambda_c(\mu)$, approximately $2.082$ for $\mu=2.6792$. The thin
margin therefore reflects our use of a single quadratic estimate,
uniform over the whole parameter quadrant, rather than an intrinsic
difficulty at activity $2$. These numerical observations are not
used in the proofs.
\end{remark}

\section{From local contraction to exponential mixing}\label{sec:mixing}

The preceding section controls a single recursion step. Here we
combine this local estimate with the counting of self-avoiding
walks to control the cumulative influence of distant boundary
disagreements. This will establish the spatial mixing and uniqueness
assertions of Theorem~\ref{thm:main}.

Let $c_n$ denote the number of $n$-step self-avoiding walks from a
fixed vertex of the square lattice, and $\mu_2=\lim c_n^{1/n}$.
By \cite{PT00}, $\mu_2\leq2.679192495<\lambda$.
Thus $c_n\leq C_\lambda\lambda^n$ for some finite $C_\lambda$.

Fix the parameters and the potential selected in
Lemma~\ref{lem:contraction}. Use its uniform bound $s_*<1/\lambda$
on the sum of squared row coefficients at any non-root step.
Let $S_0\geq s_*$ be a uniform bound for this sum at a root
(where the number of free neighbors may be four rather than
three). Such a bound exists by \eqref{eq:J} and compactness.
The same two constants can be used over the entire real
parameter region, because there are only two possible potentials.

Compare two boundary assignments which may differ only on a set
$\mathcal D$ of exterior incidences of the original graph. In each reduced
graph $G$, retain only those incidences of $\mathcal D$ whose interior
endpoint still belongs to $G$; all newly created incidences have
common assignments in the two systems. For a vertex $i\in G$ let
$E(G,i)$ be the maximum of the absolute difference in potential
coordinates over both signs and all pairs of assignments agreeing
outside this restricted disagreement set. If no disagreement
incidence is attached to $i$, then
\begin{equation}\label{eq:error}
E(G,i)\leq
\max_{a_j\geq0,\ \sum_j a_j^2\leq S_i}
\sum_{j\sim i,\,j\in G}a_j E(G-i,j),
\end{equation}
where $S_i=S_0$ at the root and $s_*$ at a non-root step.
To see this, compare the two outputs for one fixed sign.
The factor $w_i(v)$ is common to the two systems. In each child
block the corresponding two inputs differ only in the original
disagreement incidences, since the telescoping procedure inserts
the same new spins for this particular output sign. Integrate
the derivatives along the straight segment joining the two
vectors of potential inputs. With $L_j(u)$ the block norm at
interpolation parameter $u\in[0,1]$, one can take
$a_j=\int_0^1 L_j(u)\,du$. Minkowski's inequality gives
\[
\left(\sum_j a_j^2\right)^{1/2}
\leq\int_0^1\left(\sum_j L_j(u)^2\right)^{1/2}du
\leq \sqrt{S_i}.
\]
Each child difference is bounded by $E(G-i,j)$, irrespective of
which intermediate incidence assignment was used. Taking the
maximum over the signs and boundary assignments before expanding
the recurrence is crucial: there is no additional factor of two
per recursion level.

The distinction between the recursion of partition functions
and the recursion of error bounds is worth emphasizing.
A single geometric walk can occur with several assignments
of missing incidences in the former. In the latter, the
quantity $E(G,i)$ already takes a maximum over these
assignments as well as the two signs. It consequently depends
only on the remaining vertex set, the current vertex, and the
specified set of possible disagreements. The next error
bound has one child per free neighbor, not one child per
sign or incidence assignment. This is what permits counting
ordinary self-avoiding walks.

Expanding \eqref{eq:error} along the geometric recursion tree,
choose a maximizing coefficient vector at each node. If $P_\gamma$
is the product of coefficients along a branch of length $n$, then
\[
\sum_{|\gamma|=n}P_\gamma^2\leq S_0s_*^{n-1}.
\]
To see this directly, at depth one the sum is at most $S_0$.
At each later step the contributions from the children of
a path $\gamma$ sum to $P_\gamma^2\sum_j a_j^2\leq
s_*P_\gamma^2$. Summing over the paths at the preceding depth
gives the estimate by induction. Thus the squared mass can
be controlled even when the sum of absolute coefficients
at an individual vertex exceeds one.
By Cauchy--Schwarz the sum of the branch weights at depth $n$
is at most $(c_n S_0s_*^{n-1})^{1/2}$. If the exterior endpoints of disagreement incidences are at
lattice distance at least $\ell\geq2$ from $i$, stop the expansion
at depth $\ell-1$;
the errors there are uniformly bounded by the diameter of
$\phi_c([0,2])$. Branches terminating before that depth have
zero error, because no disagreement can be attached to their
terminal site. With $M_0=\max_{c\in\{1,1/4\}}\phi_c(2)$
and $\rho=\sqrt{\lambda s_*}<1$, we obtain
\[
E(G,i)\leq M_0\sqrt{c_{\ell-1}S_0s_*^{\ell-2}}
\leq M_0\sqrt{C_\lambda S_0\lambda}\,\rho^{\ell-2}.
\]
The inverse potentials and the normalization
$(1+R_++R_-)^{-1}$ are uniformly Lipschitz on their respective
real compact domains. This proves the stated total variation
bound after absorbing constants and the case $\ell=1$ into $C$.

The comparison also permits common additional spin fixings:
remove the fixed vertices and use their spins at the missing
incidences. The same estimates apply. By successive conditioning, the joint marginal on a finite
set $F$ admits the same type of estimate: one can bound its
total variation distance by the sum of the single-site bounds
over $i\in F$. Indeed, order the sites of $F$ and compare their
conditional laws as long as the previously sampled spins agree.

Existence of Gibbs measures follows from compactness and continuity
of the finite-range specifications. For any two such measures,
the DLR equations express their marginals on $F$ as averages of
finite-volume marginals over their respective exterior
configurations. The uniform bound just obtained makes the
difference of these averages tend to zero as the volume
increases, because $F$ remains fixed and its distance to the
exterior tends to infinity. Since all finite marginals agree,
the two Gibbs measures coincide.

\paragraph{Decay of correlations.}
A useful consequence of the strong spatial mixing estimate is
exponential decay of truncated correlations of bounded local
observables. To make the connection explicit, let $F,F'$ be
disjoint finite sets, and let $g$ and $h$ depend only on the
spins in $F$ and $F'$, respectively. In a finite volume, compare
the conditional expectations of $g$ for any two fixings of
the spins in $F'$ with positive probability. The joint-marginal
bound above shows that their difference is at most
$2\|g\|_\infty C |F|\rho^{\operatorname{dist}(F,F')}$,
where the distance is the minimum lattice distance between
the sets. Since the unconditional expectation is an average
of the conditional expectations, the identity
\[
\operatorname{Cov}(g,h)=
\mathbb E\big[h(\mathbb E[g\mid\sigma_{F'}]-\mathbb E[g])\big]
\]
gives
\[
|\operatorname{Cov}(g,h)|
\leq 2 C\|g\|_\infty\|h\|_\infty |F|
\rho^{\operatorname{dist}(F,F')}.
\]
Passing to the unique infinite-volume measure preserves this
bound. In particular, both the spin correlations and the
occupation correlations decay exponentially after subtraction
of their respective products of expectations. The same
argument and bound pass to the limiting specifications in the
following proof.

\begin{remark}[Complete analyticity]\label{rem:DS}
The estimate of Theorem~\ref{thm:main} holds in every finite
$\Lambda\subset\Z^2$, not only in boxes or regular domains, and for
all boundary conditions. Let $\Delta\subset\Lambda$, write
$\pi_\Delta^\tau$ for the joint law of the spins in $\Delta$, and let
two boundary conditions differ only at a single site
$j_0\notin\Lambda$.
Summing the single-site bounds over $\Delta$, as in the bound for
joint marginals above, and using that at most $4n$ sites lie at
distance $n$ from $j_0$, we obtain
\[
\|\pi_\Delta^\tau-\pi_\Delta^{\widetilde\tau}\|_{\TV}
\leq C\sum_{i\in\Delta}\rho^{\operatorname{dist}(i,j_0)}
\leq C'\rho'^{\,\operatorname{dist}(\Delta,j_0)}
\]
for any $\rho'\in(\rho,1)$, with $C'$ depending only on $C$, $\rho$
and $\rho'$. This is the strong mixing condition of Dobrushin and
Shlosman for the class of all finite volumes, one of the twelve
conditions shown in \cite{DS87} to be equivalent for finite-range
interactions on $\Z^d$ with a finite single-spin space; interactions
satisfying them are called completely analytical. Hence the BEG
interaction on $\Z^2$ is completely analytical at every point with
$\beta>0$, $x\le0$, $y\le-1$. This remark is not used in
Section~\ref{sec:analytic}, which proves the analyticity of the
pressure directly.
\end{remark}

\begin{proof}[Proof of Corollary~\ref{cor:zero}]
The constants in Lemma~\ref{lem:contraction} and in the
real spatial mixing argument can be chosen uniformly on
$0<q\leq1$, $0<B\leq A\leq1$: use the larger of the bounds
for the two potentials, both of which are bounded on $[0,2]$
and have Lipschitz inverses there (on their respective image
intervals). Hence the boundary-influence estimate is independent
of $\beta$ for fixed $(x,y)$ in the stated region.

The normalized finite-volume conditional probabilities are
ratios of polynomials in $q,A,B$. For any incidence assignment
the all-zero configuration has weight one, so the normalizing
partition function is at least one even when some weights vanish.
The conditional probabilities therefore extend continuously to
the limiting weights as $\beta\to\infty$. The consistency
identities for the finite-volume kernels pass to the limit,
since for nested finite volumes they involve only finite sums
and products of these probabilities. This is important in the
presence of hard constraints: the limiting kernels genuinely
form a specification, not merely a collection of separate
finite-volume limits. If $x<0$, the
limiting single-site nonzero weight is $q=0$ and the Gibbs
measure is concentrated on the all-zero configuration.
If $x=0$, the limiting weights are $(1,0,0)$ on AD and
$(1,1,0)$ at FAD. The uniform boundary-influence bound passes
to each of these limiting specifications by continuity in
every finite volume. The specifications are continuous in the
boundary spins, because the interactions have finite range and
the normalizing denominator is always positive. Existence
follows by compactness, and uniqueness follows from the
boundary-influence bound by the same argument as above.
\end{proof}

\section{Complex zero-freeness and analytic pressure}\label{sec:analytic}

It remains to establish the analyticity assertion of
Theorem~\ref{thm:main}. We extend the preceding contraction argument
to a complex neighborhood of a fixed real parameter point.
The summability of recursive influences allows us to obtain
a zero-free neighborhood independent of the volume; analyticity
of the infinite-volume pressure then follows by a normal-family
argument.

The geometric estimate in Section~\ref{sec:mixing} can be
viewed as a bound on the response of the recursion to errors
introduced at a prescribed depth. In the real boundary
comparison, there is no source of error until the recursion
reaches a disagreement incidence. Its effect is therefore
exponentially small in the distance to the boundary
disagreement. For perturbations of the parameters, however,
a small error is introduced at every step, even at a leaf.
The relevant quantity is now the sum of the response bounds
over \emph{all} depths. Their exponential decay is precisely
what makes this sum finite. We do not assume that the
infinite-volume measure at a complex parameter is defined:
the argument is entirely about finite-volume partition
functions, with estimates independent of their size.

Fix a point $(q_0,A_0,B_0)$ with positive real weights
$0<q_0\leq1$, $0<B_0\leq A_0\leq1$. Keep the chosen $c$ fixed
throughout this proof. At the center all ratios are bounded away
from zero by $q_0 B_0^4$, uniformly in the graph and the incidences.
The real potential inputs belong to the compact interval
$I=\phi_c([2q_0B_0^4,2q_0])$.
The inverse potential is the entire function
$c^{-1}\sinh^2 z$. For real inputs in $I$ and parameters at
the center, the denominators of the recursion are positive and
its output is strictly positive, uniformly on each of the finitely
many local boundary assignments and possible row sizes.
Consequently, the recursion maps in potential coordinates
are holomorphic on a uniform product neighborhood of these
real input and parameter compacts, using the analytic branch
of $\phi_c$ on a neighborhood of the positive output interval.
For the input coordinates we use the convex tube
$I_\epsilon=\{\xi\in\C:\operatorname{dist}(\xi,I)<\epsilon\}$, so
straight segments between central and perturbed potential inputs
stay in it. In the complex setting, $L_j$ denotes the sum of the
moduli of the two holomorphic partial derivatives in the $j$th
child block.

The constants are chosen in the following order. By continuity,
compactness and the uniform margin in Lemma~\ref{lem:contraction}
at the center, there are $\epsilon_0>0$ and $\eta_0>0$ such that,
for inputs in the closure of $I_{\epsilon_0}$ and parameters in the
closed polydisc of radius $\eta_0$ about the center, all
denominators and the potential branches are well defined and the
squared row sums are bounded by constants $S_0$ (at a root) and
$s_*$ (elsewhere) with $\lambda s_*<1$. These are the real
constants slightly enlarged; the polydisc may contain real points
outside the original parameter region, or on the other side of
$A=1/2$, since $c$ is kept fixed. On the same set, the direct
parameter change of the maps at real inputs is at most $K$ times
the distance of the parameters from the center, for a finite $K$.
Next choose $\epsilon\leq\epsilon_0$ so small that a pair of
potential ratios within $\epsilon$ of their central real values has
its inverse-transformed ratio sum $1+R_i(+1)+R_i(-1)$ within $1/2$
of the central real sum. Finally, $\eta\leq\eta_0$ is chosen below,
and the parameters are restricted to the polydisc of radius
$\eta$.

Consider the absolute error between complex and central real
potential ratios, taking the maximum over signs and incidence
assignments, with identical assignments at the two parameter
points.
Induct on the number of vertices, simultaneously proving that
the partition function is nonzero and all potential ratios have
error at most $\epsilon$. The empty graph is immediate.
For the induction step all child systems have fewer vertices,
so their partition functions are nonzero. The algebraic
telescoping identity defines the current ratios (the denominator
$Z_G(\sigma_i=0)$ is the partition function of a smaller system).
To bound the resulting error, first vary the inputs while
keeping the complex parameters fixed, and then compare the
complex and central real parameters at the central real inputs.
The first difference is estimated by integrating the complex
derivatives on the straight input segments; the second is
bounded by $K\eta$. Thus the very same scalar inequality as
\eqref{eq:error} applies with a source $K\eta$ at each vertex,
now also at terminal vertices. Expansion along the geometric
recursion tree gives
\[
E(G,i)\leq K\eta\left[1+\sum_{n\geq1}
(c_n S_0s_*^{n-1})^{1/2}\right].
\]
Indeed, the source at depth $n$ is multiplied by the sum of
the branch weights at that depth, and the same quadratic estimate
as in the real argument is valid. The bracket is bounded above by
\[
M=1+\frac{\sqrt{C_\lambda S_0\lambda}}{1-\sqrt{\lambda s_*}},
\]
independently of the size of the graph. Take $\eta$ sufficiently
small that $K\eta M<\epsilon$. By our choice of $\epsilon$, the
sum $1+R_i(+1)+R_i(-1)$ then differs from its central real value
by less than $1/2$. The real value is at least one, so
\[
Z_G=Z_G(\sigma_i=0)\big(1+R_i(+1)+R_i(-1)\big)\ne0.
\]
This closes the induction. It is the uniformity of $M$,
rather than an estimate for a fixed finite volume, that gives
a common zero-free neighborhood. The radius of that
neighborhood may depend on the real center; in particular,
no uniform complex radius is claimed as the temperature
approaches zero.

The ratio sums lie in a uniformly bounded neighborhood of the
positive interval $[1,3]$, in the right half-plane.
Choose the logarithm there which is real on the positive axis.
Deleting the vertices in any fixed order and assigning zero to
each new missing incidence gives
\[
\log Z_G=\sum_{j=1}^{|G|}
\log\big(1+R_{i_j}(+1)+R_{i_j}(-1)\big),
\]
with the ratios on the right computed in the successive reduced
systems. This is a holomorphic logarithm of the normalized
partition function, since the empty graph has partition function
one. Each summand is uniformly bounded. Consequently the
volume-normalized logarithms form a locally bounded holomorphic
family on the common polydisc.

For real positive $q,A,B$ in the polydisc (including points
outside the original repulsive parameter region), the usual
finite-range thermodynamic limit exists along square boxes.
On that real open set our logarithms coincide with the real
logarithms. Any subsequential holomorphic limit therefore agrees
with the real pressure there. The identity theorem, applied
successively in the three variables, shows that two such
holomorphic limits coincide throughout the polydisc. Normal-family
compactness now gives convergence of the full sequence to a
holomorphic pressure, locally uniformly.
Finally the map $(\beta,x,y)\mapsto(q,A,B)$ is entire.
This proves Theorem~\ref{thm:main}.

\section{The honeycomb lattice and more general graphs}\label{sec:honeycomb}

Let $\mathbb H$ denote the honeycomb lattice, in which every vertex
has three neighbors, and consider the BEG model on $\mathbb H$ with
the same nearest-neighbor pair energy. Since $\mathbb H$ is bipartite,
the regions of the zero-temperature phase diagram are given by the
same comparisons of pair energies as on $\Z^2$; in particular the
quadrant $x\le0$, $y\le-1$ again consists of a sector of $D$, the AD
line and the FAD point. The connective constant of $\mathbb H$ is
$\mu_{\mathbb H}=\sqrt{2+\sqrt2}\approx1.848$ \cite{DCS12}.

\begin{theorem}\label{thm:honeycomb}
Theorem~\ref{thm:main} and Corollary~\ref{cor:zero} hold with $\Z^2$
replaced by $\mathbb H$, the pressure being taken along any van Hove
sequence of finite subsets of $\mathbb H$.
\end{theorem}

\begin{proof}
We indicate the changes. Each vertex of $\mathbb H$ belongs to three
edges, so the normalized single-site weight is $q^{\sigma_i^2}$ with
$q=e^{3\beta x}\in(0,1]$, and the edge matrix $W$ is unchanged. The
ratio recursion of Section~\ref{sec:recursion} is unchanged, with
$R_i(v)\in[qB^3,q]$; the root of the recursion has at most three
children and every other vertex at most two. Lemma~\ref{lem:contraction}
applies as stated, since it covers rows with $k\le3$. In
Section~\ref{sec:mixing} we use the number of $n$-step self-avoiding
walks from a vertex of $\mathbb H$, which is at most
$3\cdot2^{n-1}\leq\frac32\lambda^n$ since every vertex has three
neighbors; the exact value of $\mu_{\mathbb H}$ is not needed. Since
the root now has at most three children, Lemma~\ref{lem:contraction}
also allows $S_0=s_*$. With these changes the
proofs in Section~\ref{sec:mixing}, including that of
Corollary~\ref{cor:zero}, and in Section~\ref{sec:analytic} apply
verbatim. In Section~\ref{sec:analytic} the ratios at the center are
bounded below by $q_0B_0^3$, and the real thermodynamic limit exists
along van Hove sequences because the interaction is periodic and of
finite range.
\end{proof}

Since $\mu_{\mathbb H}$ is well below $67/25$, the argument has a large
margin on $\mathbb H$: any $\lambda>\mu_{\mathbb H}$ may be used in
Section~\ref{sec:mixing}, which gives the smaller rate
$\rho=\sqrt{\lambda s_*}$. At zero temperature the model on AD is the
hard-core gas on $\mathbb H$ with activity $2$, and at FAD it is the
Widom--Rowlinson model on $\mathbb H$ with unit activities.

Grouping the two vertices of each unit cell of $\mathbb H$ into a
single site with spin space $\{-1,0,1\}^2$ turns the model into a
finite-range interaction on $\Z^2$. Since Theorem~\ref{thm:honeycomb}
gives the boundary-influence estimate in every finite subset of
$\mathbb H$, the argument of Remark~\ref{rem:DS} shows that this
interaction is also completely analytical at every point with
$\beta>0$, $x\le0$, $y\le-1$.

\begin{remark}[More general graphs]\label{rem:graphs}
The proofs of uniqueness and strong spatial mixing use the lattice
only through two properties: every vertex has degree at most four, and
the number of self-avoiding walks of length $n$ starting at a vertex
is at most $C\lambda^n$, with $\lambda=67/25$ and $C$ independent of
the starting vertex. On any connected infinite graph with these two
properties, with the single-site weight
$e^{\deg(i)\beta x\sigma_i^2}$, the uniqueness and strong spatial mixing
statements of Theorem~\ref{thm:main} and Corollary~\ref{cor:zero} hold
with the same proofs, the distance being the graph distance. For
graphs of maximum degree three the second property is automatic,
since there are at most $3\cdot2^{n-1}$ such walks. For the
analyticity statement one needs in addition that, along some
sequence of finite subsets with vanishing boundary fraction, the
finite-volume pressures converge for all real parameters in a
neighborhood of the point, as on periodic lattices.
Section~\ref{sec:analytic} then applies, with the finitely many
single-site weights $e^{d\beta x}$, $d\le4$, as independent
variables.
\end{remark}

\section{Concluding comments}\label{sec:comments}

We briefly discuss the relation of the all-positive-temperature
result to the ground-state models on AD and at FAD, and contrast
the two-dimensional situation with what is known or expected in
higher dimensions.

In dimension two, uniqueness in Theorem~\ref{thm:main} implies
invariance of the Gibbs measure under spin reversal and all
lattice translations. Both magnetization and sublattice occupation
asymmetry therefore vanish, excluding reentrant symmetry breaking
throughout the parameter region considered here. The question of
all-temperature uniqueness in the remainder of $D$, namely
$y>-1$, is not addressed by the present theorem. On the boundary
line $DF$ of $D$, where $1+2x+y=0$ and $y>-1$, the Gibbs measure is
unique at low temperature for $-1<y<3$ in every dimension $d\ge2$
\cite{LimaDF}.

Corollary~\ref{cor:zero} gives uniqueness also for the
zero-temperature specifications. At FAD, the
zero-temperature weights are $(q,A,B)=(1,1,0)$, corresponding to
the lattice Widom--Rowlinson model with unit activity for each
species, whose uniqueness was already known \cite{H83,LMPS23}.
On AD, where $x=0$ and $y<-1$, the zero-temperature weights are
$(q,A,B)=(1,0,0)$. The occupied sites form an independent set,
and their two possible spin signs give the hard-core lattice
gas with activity $2$, for which strong spatial mixing on $\Z^2$
is known for all activities below $2.388$ \cite{RSTVY13}, and
beyond \cite{VVY15,SSSY17}.
Corollary~\ref{cor:zero} recovers these limiting results in the
same framework as the positive-temperature theorem. It does not
assert analyticity at zero temperature.

In higher dimensions the picture changes. At FAD, a nonzero
spontaneous magnetization at zero temperature is expected already
in dimension three, supported by the numerical results of
\cite{LMPS23}. For sufficiently large $d$, magnetic ordering
follows from the high-dimensional results for the lattice
Widom--Rowlinson model; see \cite[Section~3.1.3]{PS26}. An explicit
dimension, $d\ge89$, is obtained in \cite{LimaFAD}, where it is also
shown that, in sufficiently high dimension, the magnetization is
positive at every $\beta\ge\ln2$, so that at FAD the Gibbs measure
passes from uniqueness at high temperature to ferromagnetic order at
low temperature.
On the AD line at zero temperature, the natural form of order
is instead the breaking of the symmetry between the even and
odd sublattices. Since the limiting model is the hard-core gas
of activity $2$, this symmetry breaking is known to occur for
sufficiently large $d$ \cite{GK04,PS26}, and is expected
also in dimension three. For the BEG model on AD it holds at zero
temperature for $d\ge48$, and at sufficiently low positive
temperature for $d\ge49$ \cite{LimaAD}. These high-dimensional
results are consistent with the mean-field phase diagrams of
\cite{HB91}, which show ferromagnetic order at FAD and
antiquadrupolar order on AD at low temperature, whereas in two
dimensions Theorem~\ref{thm:main} excludes both.

These contrasting ground-state limits motivate the study of
reentrance in higher dimensions for parameters in the interior of
$D$ close to the AD line and the FAD point. For $x<0$ and $y\leq-1$,
the model is unique at sufficiently high and sufficiently low
positive temperatures in every fixed dimension: at high temperature
this follows from Dobrushin's criterion by continuity at $\beta=0$,
while at low temperature every single-site conditional law assigns
probability at least $(1+2e^{2d\beta x})^{-1}$ to spin zero.
Thus the Dobrushin sum is at most
$2d\,2e^{2d\beta x}/(1+2e^{2d\beta x})$, which tends to zero.
Consequently, the existence of an ordered Gibbs state at an
intermediate temperature for such parameters would establish
reentrant ordering. The mean-field predictions of \cite{HB91}
provide motivation for this question, but the ground-state
ordering on AD or at FAD does not by itself prove reentrance in
the interior of $D$.

\appendix
\section{Algebraic positivity certificate}\label{app:cert}

For completeness, we give an exact algebraic verification of
\eqref{eq:rational} at the interaction vertices used in
Section~\ref{sec:contraction}. The verification uses polynomial
coefficients on the whole square $[0,2]^2$, without any subdivision
or square-root approximation.

Retain $c=1/4$, $\lambda=67/25$, $t=(r+s)/2$ and
$h=(Ar+Bs)/2$. Define the polynomials
\begin{align*}
D_0&=2+t+h,\\
X&=r(1+cr)\big(A-1+(A-B)s/2\big)^2,\\
Y&=s(1+cs)\big(B-1+(B-A)r/2\big)^2,\\
H&=\big[\tfrac{23}{100}D_0+5(t-h)\big](1+h)^2(1+t)^2,\\
P&=H-\tfrac{\lambda}{2}D_0(X+Y),\\
Q&=P^2-\lambda^2D_0^2XY.
\end{align*}
Since $X,Y\geq0$ and $D_0>0$, inequality \eqref{eq:rational}
is equivalent to $P>\lambda D_0\sqrt{XY}$, or equivalently
to $P>0$ and $Q>0$. At $(A,B)=(1,1)$, the original inequality
is immediate because $X=Y=0$. At each of the other three vertices,
we verify positivity of $P$ and $Q$ on the whole square by the
following elementary coefficient criterion.

If $F(r,s)=\sum_{a=0}^m\sum_{b=0}^n f_{ab}r^as^b$ is a
polynomial of bidegree $(m,n)$, its Bernstein coefficients on
$[0,2]^2$ are
\[
b_{ij}=
\sum_{a=0}^{i}\sum_{b=0}^{j} f_{ab}2^{a+b}
\frac{\binom{i}{a}}{\binom{m}{a}}
\frac{\binom{j}{b}}{\binom{n}{b}},
\qquad 0\leq i\leq m,\quad 0\leq j\leq n.
\]
Indeed, writing $u=r/2$, $v=s/2$ and
$B_{i,m}(u)=\binom mi u^i(1-u)^{m-i}$, we have
\[
F(r,s)=\sum_{i=0}^m\sum_{j=0}^n
b_{ij}B_{i,m}(u)B_{j,n}(v).
\]
For clarity, the coefficient formula follows by expanding
each monomial using the elementary univariate identity
\[
u^a=\sum_{i=a}^m
\frac{\binom ia}{\binom ma}\,B_{i,m}(u).
\]
Indeed,
$\binom mi\binom ia/\binom ma=\binom{m-a}{i-a}$,
so the right-hand side is $u^a$ multiplied by the binomial
expansion of $(u+(1-u))^{m-a}=1$. Applying the same identity
to $v^b$, and recalling that $r=2u$, $s=2v$, gives the
stated two-variable formula.

The basis functions are nonnegative and their products sum to
one on the square, so $F\geq\min_{i,j}b_{ij}$.
This is why a finite rational calculation suffices to establish
a strict inequality on a continuum of input ratios. The
minimum coefficient is a lower bound on the polynomial, not
a numerical search for its minimum.
Table~\ref{tab:cert} records the exact minimum coefficients
for the two polynomials at each nontrivial vertex.

\begin{table}[h]
\centering
\begin{tabular}{ccccc}
\toprule
$(A,B)$ & $\deg P$ & $\min b_{ij}(P)$
        & $\deg Q$ & $\min b_{ij}(Q)$\\
\midrule
$(1/2,0)$ & $(5,3)$ & $23/50$ & $(10,6)$ & $529/2500$\\
$(1/2,1/2)$ & $(5,5)$ & $23/50$ & $(10,10)$ & $529/2500$\\
$(1,0)$ & $(5,3)$ & $23/50$ & $(10,6)$ & $529/2500$\\
\bottomrule
\end{tabular}
\caption{Exact minimum Bernstein coefficients on $[0,2]^2$.
Here degrees are bidegrees.}
\label{tab:cert}
\end{table}

The certificate involves $24+77+36+121+24+77=359$ Bernstein
coefficients, all strictly positive. Table~\ref{tab:cert} lists
their minima, which are the corner coefficients $P(0,0)=23/50$ and
$Q(0,0)=(23/50)^2$. The following reproducible code uses exact symbolic
polynomial arithmetic (SymPy) and verifies every entry; no
floating-point operation is needed.

\small
\begin{verbatim}
from sympy import symbols, Poly, Rational as R
from math import comb, factorial

r,s = symbols('r s')
t = (r+s)/2
lam,c = R(67,25),R(1,4)
assert sum(R(231,250)**j/factorial(j)
           for j in range(5)) > R(5,2)
assert lam*R(149,400) < 1

def bernstein_min(F):
    p = Poly(F,r,s)
    m,n = p.degree_list()
    terms = p.terms()
    coeffs = [
        sum(w*2**(a+b)*R(comb(i,a),comb(m,a))
            *R(comb(j,b),comb(n,b))
            for (a,b),w in terms if a<=i and b<=j)
        for i in range(m+1) for j in range(n+1)]
    return (m,n),min(coeffs),len(coeffs)

vertices = [(R(1,2),0),(R(1,2),R(1,2)),(1,0)]
count = 0
for A,B in vertices:
    h = (A*r+B*s)/2
    d = 2+t+h
    X = r*(1+c*r)*(A-1+(A-B)*s/2)**2
    Y = s*(1+c*s)*(B-1+(B-A)*r/2)**2
    H = (R(23,100)*d+5*(t-h))*(1+h)**2*(1+t)**2
    P = H-lam*d*(X+Y)/2
    Q = P**2-lam**2*d**2*X*Y
    dp,mp,np = bernstein_min(P)
    dq,mq,nq = bernstein_min(Q)
    expected = (5,5) if A==B else (5,3)
    assert dp==expected and dq==tuple(2*k for k in dp)
    assert mp==R(23,50) and mq==R(529,2500)
    count += np+nq
    print(A,B,dp,mp,dq,mq)
assert count==359
\end{verbatim}
\normalsize

\section*{Acknowledgment of AI Assistance}
The author acknowledges the use of ChatGPT (OpenAI) in exploring the
quantitative estimates, preparing the rational certificate and
drafting the exposition, and of Claude (Anthropic), an AI model
accessed through claude.ai, in the critical review of the
manuscript, an independent check of the certificate and the checking
of the literature. The author checked all mathematical arguments and
takes full responsibility for the content of the article.

\end{document}